# At the origin of high adherence in PSA foam tapes

Antoine Fleury[a], Bruno Bresson[a], Chung Yuen Hui[b], Eric Desnoux[c], Costantino Creton[a], Etienne Barthel[a] and Matteo Ciccotti*[a]

We investigate the exceptional adhesion performance of pressure-sensitive adhesive (PSA) foam tapes by linking microscale damage mechanisms to macroscopic peel behavior. Using instrumented peel tests, side-view imaging, and microscopy, we show that the key to high adherence lies in a transition from a stiff incompressible composite to a soft dissipative foam, triggered by debonding of the adhesive matrix from embedded hollow glass microspheres. This structural transformation enables large strain energy dissipation while maintaining structural integrity. We extend the Equivalent Fibril Model (EFM) to accurately predict adherence energy in the high-performance regime and identify a master curve between the shape of the debonding region and adherence energy. This “Time–Temperature–Interface Equivalence” enables fast, image-based assessment of adhesive performance and provides a unified framework bridging fracture and cohesive zone models. Our findings offer fundamental insights and practical tools for the design and evaluation of advanced structural adhesives.

## 1 Introduction

Foam-based pressure-sensitive adhesives (PSAs) are widely used in high-performance applications—including automotive, aerospace, construction and electronics—where both strong, durable bonding and damage tolerance are critical[1]. Among these, acrylic foam tapes such as 3M’s VHB series stand out for their ability to combine high peel strength, long-term shear resistance, and reusability in a single system. However, despite their industrial relevance, the micromechanical origins of their exceptional adhesive performance remain poorly understood, especially in comparison to extensively studied thin office tapes.

Most existing models of PSA behavior focus on thin ($\sim 20$ µm) adhesive layers. Both the ability of good contact formation on most substrates and the significant resistance to debonding ($\sim 100$ $J/m^2$) strongly rely on the triggering of the soft viscoelastic properties of the adhesive[2]. The mechanisms of debonding in office tapes have been widely investigated and quantitatively linked to the large strain extension of an array of fibrils that spontaneously form when debonding the confined adhesive (cf. Fig. 1a) leading to the abandoning of the classical stress singularities approaches of fracture mechanics[3] in favor of more appropriate viscoelastic foundation approaches[2,4–10] to model the adherence energy in peeling. These models, however, fall short when applied to thick ($\sim 1$ mm), structured adhesives like foam tapes, which display remarkably different debonding morphologies and energy dissipation mechanisms. Notably, foam tapes can achieve adherence energies exceeding 1000 $J/m^2$ —an order of magnitude higher than typical PSAs—without the morphological instabilities (e.g. cavitation, fingering, fibrillation) commonly observed in thin office tapes (cf. Fig. 1b).

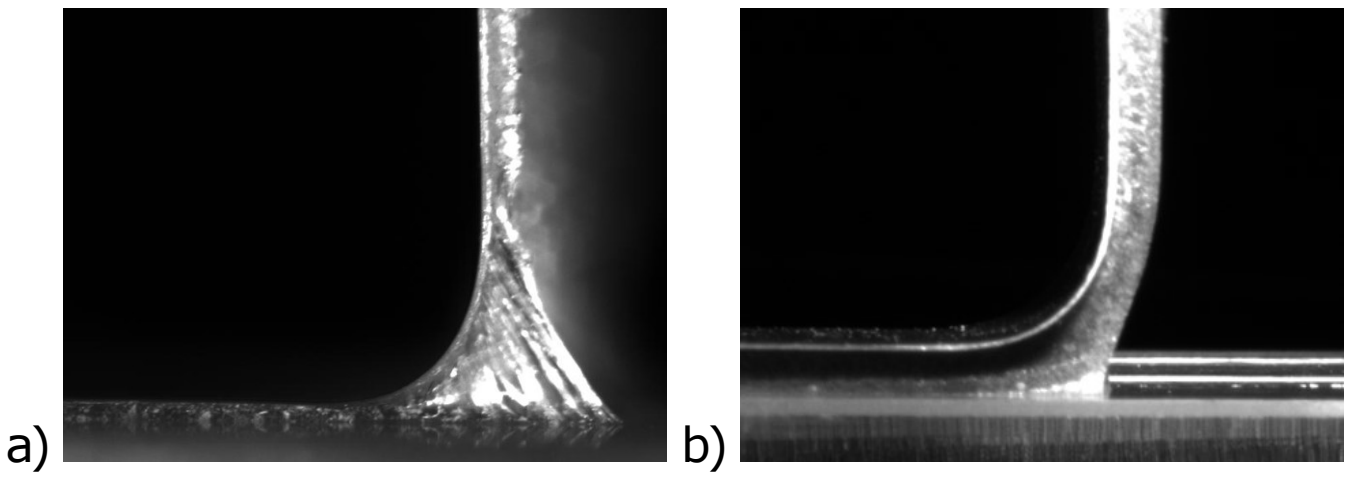

Fig. 1 Side imaging of the debonding region when peeling a thin office tape (a) and a foam tape (b).

In this work, we uncover the microscale dissipation mechanism that underlies this performance: a progressive debonding of the soft adhesive matrix from embedded hollow glass microspheres, which transforms the adhesive into a soft, compressible foam during peeling. This transition from an initially stiff, incompressible composite to a dissipative porous network is key to unlocking the material’s unique properties. We show that this mechanism not only enables large strain energy dissipation, but also reconciles strong peel, tack, and shear behavior—an uncommon combination in adhesives.

[a] *Laboratoire Sciences et Ingénierie de la Matière Molle, PSL Research University, UPMC Univ Paris 06, ESPCI Paris, CNRS, 10 rue Vauquelin, 75231 Paris cedex 05, France*
*E-mail: matteo.ciccotti@espci.fr
[b] *Field of Theoretical and Applied Mechanics, Department of Mechanical and Aerospace Engineering, Cornell University, Ithaca, NY 14853, USA*
[c] *Renault Materials Engineering Department, Techocenter, 1 Av. du Golf, 78280 Guyancourt, France*

Leveraging the side imaging of the steady-state propagation of the debonding region with our instrumented peeling test, we further demonstrate that the evolving shape of the debonding region encodes the adherence energy. First, we extend the fibrillar models into an Equivalent Fibril Model (EFM) to successfully predict adhesion in the high-adherence regime. Then, we crucially identify a master curve that collapses all the geometric data about the shape of the debonding region across varied experimental parameters (e.g. peeling velocity, substrate chemistry, adhesive damage), revealing a surprising Time–Temperature–Interface Equivalence. This study provides a quantitative, mechanistic foundation for understanding and predicting the performance of PSA foam tapes, offering practical insights for design, quality control, and new adhesive formulations. It also establishes a rare experimental link between fracture-based and fibril-based models of adhesion, bridging two historically separate frameworks within soft adhesion science.

## 2 Material characterizations

### 2.1 Morphology of the syntactic foam

The adhesive material used in the present work is 3M VHB GT6012, which is commonly used in automotive applications such as attachment of exterior add-on parts, including body side mouldings, trims and emblems. It is a double sided viscoelastic acrylic adhesive foam, which is initially shaped into tapes of 1.2 mm thickness and 12 mm width. The combined inspection of cryofractured surfaces of the adhesive by optical and SEM microscopy (cf. Fig. 2) as well as EDX spectroscopy and X-ray microtomography (cf.[11] for details) shows that the pristine adhesive is filled with hollow glass spheres with a distribution of diameter ranging between 10 and 100 µm and shell thickness of 2 µm, resulting in an approximate volume fraction of 37%, and no appreciable anisotropy in the spatial sphere distribution (cf. Fig. 3). This composite structure is called a syntactic foam[12] and we will demonstrate that its structure is crucial to obtain the excellent mechanical properties of this adhesive, while preserving a low mass density of $\rho = 700$ kg/m$^3$. In addition, the adhesive contains a small amount ($< 10\%$ volume fraction) of nanoparticle fillers, consisting of carbon black and $TiO_2$ nanoparticles that are generally used to set the commercial dark gray color, and should not have any major influence on the mechanical properties due to their low volume fraction[11].

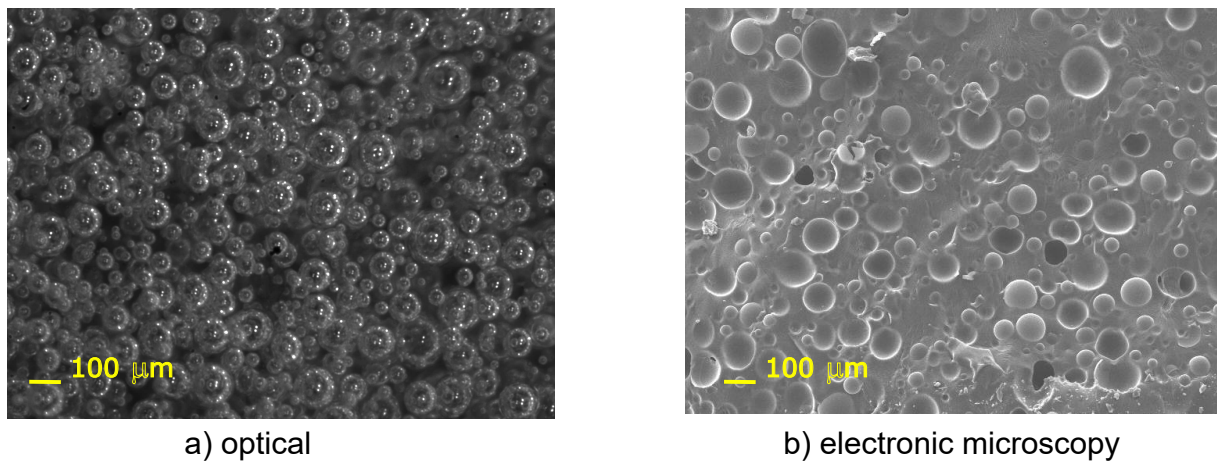

Fig. 2 (a) Optical microscope image of the foam tape before any manipulation. (b) SEM image of the criofractured fracture surfaces, where we can observe the presence of both positive and negative spherical shapes.

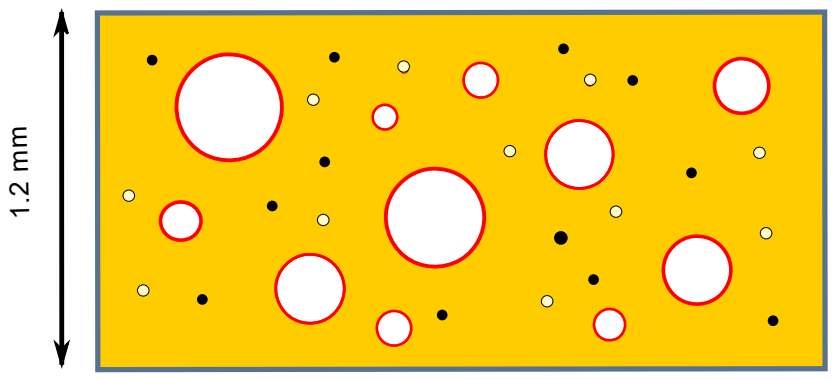

Fig. 3 Sketch of the architecture of the foam tape: the acrylic matrix is filled with 37% volume of hollow glass spheres with diameter ranging between 10 and 100 µm and $< 10\%$ volume of nanoparticle fillers (black for carbon black, light yellow for $TiO_2$.).

### 2.2 Macroscopic mechanical properties

Due to this peculiar syntactic foam structure, in its pristine condition, the adhesive is essentially an incompressible composite[12]. The linear rheology was investigated in shear by DMA and the master curve for a reference temperature of $23^\circ$C is reported in Fig. 4. Although the soft viscoelastic matrix is expected to have a similar monomer composition as thin acrylic office PSAs and to be slightly more crosslinked to reduce creep[2,6], the complex moduli of the composite are found to be ten times stiffer due to the presence of the rigid microspheres. Moreover, the low frequency behavior is found to be more elastic than typically expected for office tapes. According to Dahlquist’s criterion[13] (10 kPa $< \mu^0 <$ 100 kPa at 1 Hz), these linear properties are too stiff to easily make good contact on a generic substrate. Together with the more elastic character at low frequency, this tape would be expected to present very good performances under shear, but quite poor tack and peel. However, foam tapes can indeed be bonded conveniently and present very good performances in peel, tack and shear. Concerning the observed good contact formation despite the high shear modulus, this is probably insured by the thin micrometric layer at the boundaries, where the soft dissipative matrix is at play alone, but only for quite smooth substrates (sub-micrometric roughness), such as car paint. We will show that the incredible performances at debonding can only be accounted for by studying the nonlinear rheological properties, which reveal the activation of different specific dissipative mechanisms, that are not activated in small strain oscillations. This is common with the reinforcement strategy of other composite systems[14].

To probe the nonlinear rheology of the adhesive, we first performed large strain uniaxial extension tests up to failure at variable strain rates and temperatures by using an Instron 5980 equipped with an optical extensometer. The room temperature measurements at $23^\circ$C for a strain rate in the range $[0.05, 1]\ s^{-1}$ are reported in Fig. 8. The adhesive bands are found to be very stretchable up to more than ten times their initial length. The nominal stress-strain loading curves show both softening and hardening regimes, yet they are systematically monotonic. Moreover, as detailed in[11], they can be renormalized by applying a prefactor $A$ that has the same time-temperature dependence as the shift factors $a_T$ measured by linear rheology according to the procedure defined by Chopin et al.[9]:

$$\sigma(\varepsilon, \dot{\varepsilon}, T) = A\,(a_T \dot{\varepsilon})\sigma_{ref}(\varepsilon) \tag{1}$$

as reported in Fig. 5.

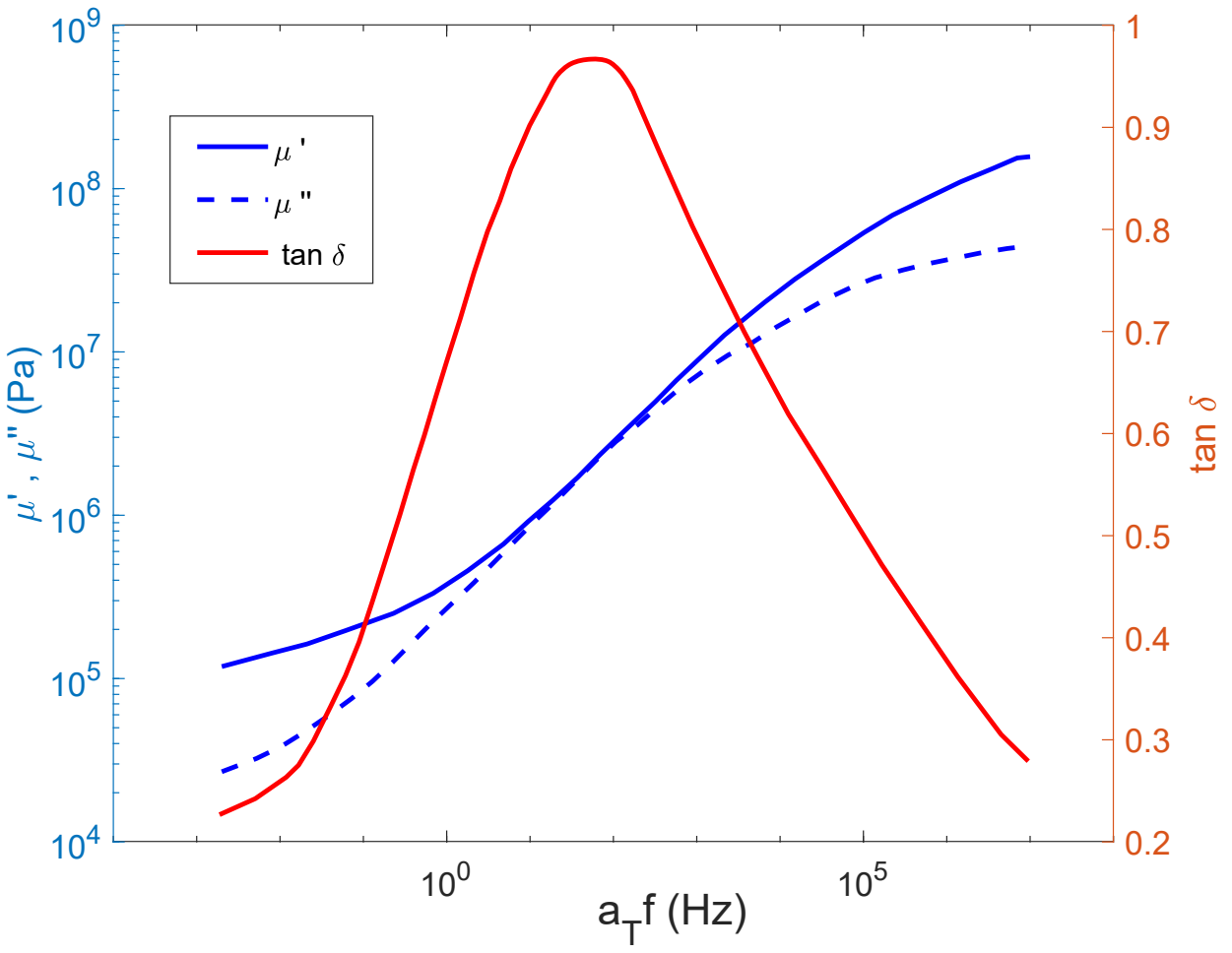

Fig. 4 Measurement of the complex viscoelastic moduli of the composite adhesive by DMA. The master curve represents the frequency dependency at a reference temperature of $23^\circ C$ (after[11]).

The large strain dissipative character of the adhesive was further explored by uniaxial cyclic testing at progressively increasing maximum stress as reported in Fig. 6. We note the presence of (1) signif cant hysteresis, (2) signif cant Mullin's like damage softening like in f lled rubbers[15], and (3) some moderate residual strain after unloading, which is slowly recovered in time. The observed nonlinear behavior is more rich than what can be predicted from linear rheology and it will be interpreted in terms of microscopic damage mechanisms in section 3.

### 2.3 Preparation of the adhesive joints

In order to perform peel tests, the double sided soft adhesive should be strongly bonded on one side to a stiffer f exible backing and on the other side to a homogeneous stiff f at substrate.

In order to comply with industrial standards for foam tapes, the backing was chosen to be a 127-μm thick anodized aluminum foil manufactured by Lawrence & Frederick Inc (Young's modulus $E_b$ = 72 GPa). On the one hand, this prevents the stretching of the adhesive layer (which has a thickness $a_0 = 1.2$ mm and modulus $E_a = 350$ kPa at 0.05 $s^{-1}$) during the peeling. On the other hand, the backing is thin enough to allow for signif cant bending in the debonding region without reaching its elastic limit[11].

The choice of using a glass plate as a substrate stems from the double objective of (1) allowing the imaging of the bonded interface from below the sample and (2) making use of well mastered surface techniques to obtain very f at and chemically homogeneous substrates with adjustable levels of adhesion.

The f rst step of substrate surface preparation involves cerium oxide chemo-mechanical polishing by wiping the substrate with a tissue presoaked in a suspension of water containing 15% volume of 200 nm diameter $CeO_2$ particles, then cleaning with acetone to remove the excess particles and drying with nitrogen f ow. This results in a very clean and homogeneous surface where dense silanol SiOH groups favor a high adhesion level.

The second step consists in modifying the adhesion level of the substrate by using glass silanization techniques to reduce the adhesion level or a commercial primer to increase it. The silanization protocol consists in f rst preparing an acidic solution:

$$\text{Solution1} = \text{IPA}(130g) + H_2O(14.5g) + HCl(0.36g)_{12M} \quad (2)$$

and then mixing it with the selected silane solution (this mix should be done quickly in a fume hood to prevent silane oxidation) according to:

$$\text{DepositingSolution} = \text{Solution1}(10g) + \text{Silane}(0.33g) \quad (3)$$

After 30 min stirring, the homogeneous solution is deposited onto the substrate surface using a pre-soaked wiper. The excess solution is removed with optical wipers to prevent dust contamination. The treated substrate is then heated at $110^\circ C$ for 30 min to remove water from the surface.

We used three different silanes to get three different adhesion levels: (a) perf uorooctyltriethoxysilane (PFOTES) for very weak adhesion, (b) octyltriethoxysilane (OTES) for weak adhesion and (c) (3-aminopropyl)triethoxysilane (APTES) for moderate adhesion, all being weaker than the untreated glass substrate. Alternatively, the commercial primer 3M AP111 was used as an adhesion promoter. The adhesive joint is eventually assembled by simple hand pressure.

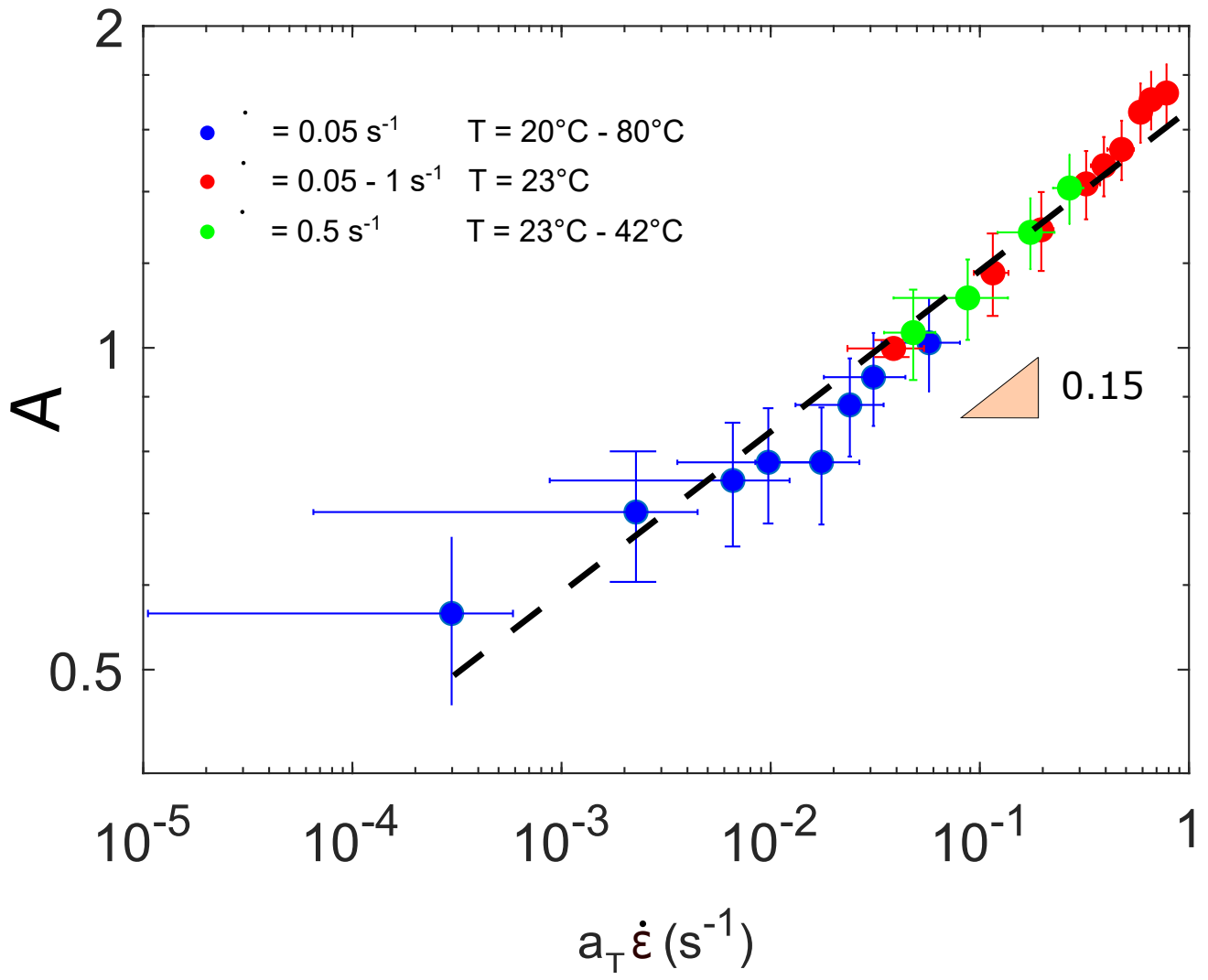

Fig. 5 Master curve for the strain rate and temperature dependency of the extensional measurements. The normalization factor $A$ def ned in Eq. (1) is plotted in the inset and then rescaled to a reference temperature $T = 23^\circ C$ by using the shift coef cients $a_T$ derived from linear rheology (cf.[11]). The strain rate dependency can be f tted by a power law with exponent β ' 0.15.

## 3 Identif cation of the microscale dissipative mechanisms

To understand the dissipative mechanisms behind the large stretchability and hysteresis observed in section 2.2, we performed some in-situ imaging during a tack test as well as on uni-axially stretched samples by both optical and SEM microscopy.

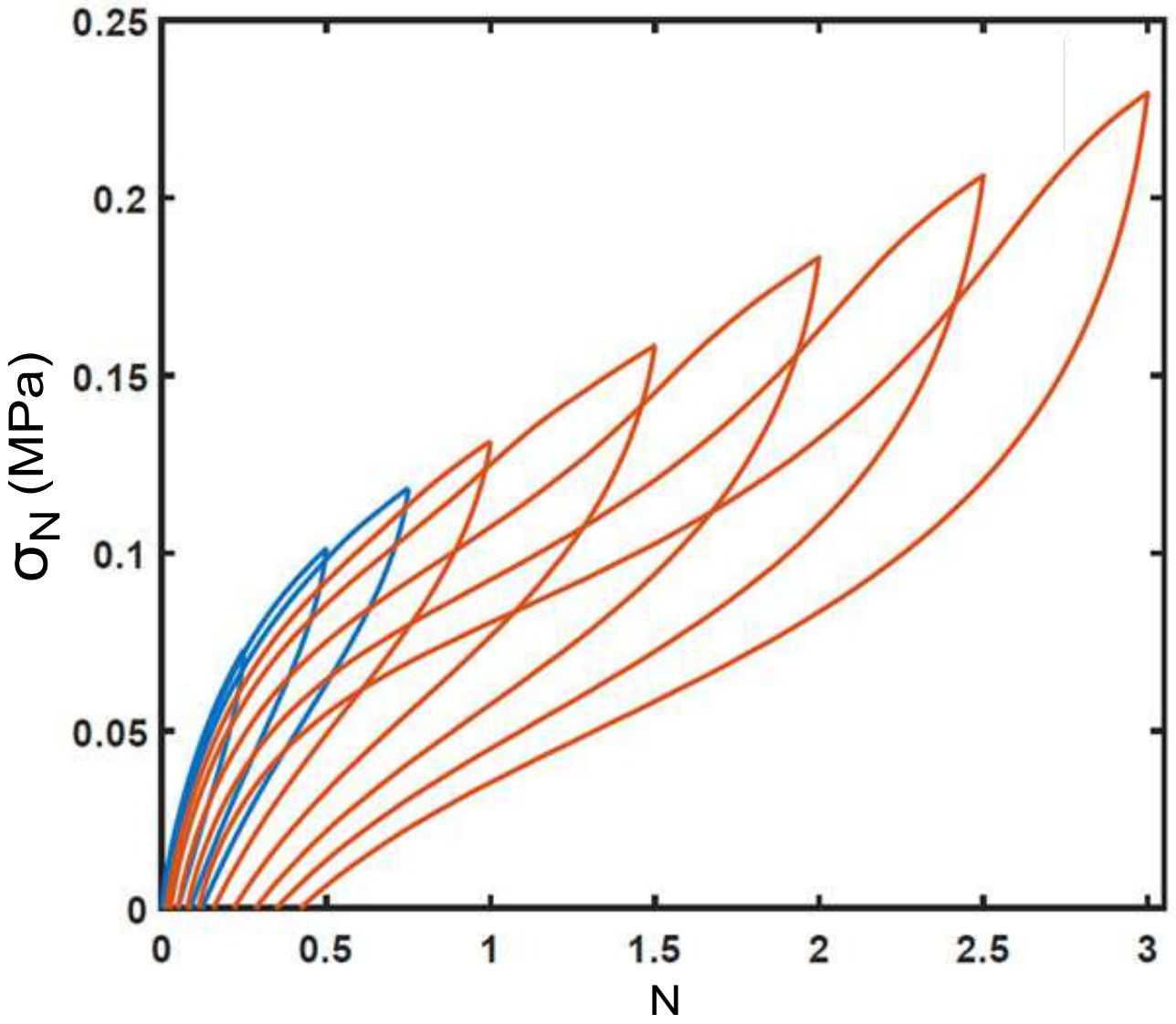

Fig. 6 Cyclic loading in uniaxial tension with progressively increasing maximum stress at e temperature of $23^{\circ}$. The nominal strain rate was $0.05s^{-1}$. The cycles are separated by a waiting time of 15 minutes. The first three cycles are plotted in blue for better visualization.

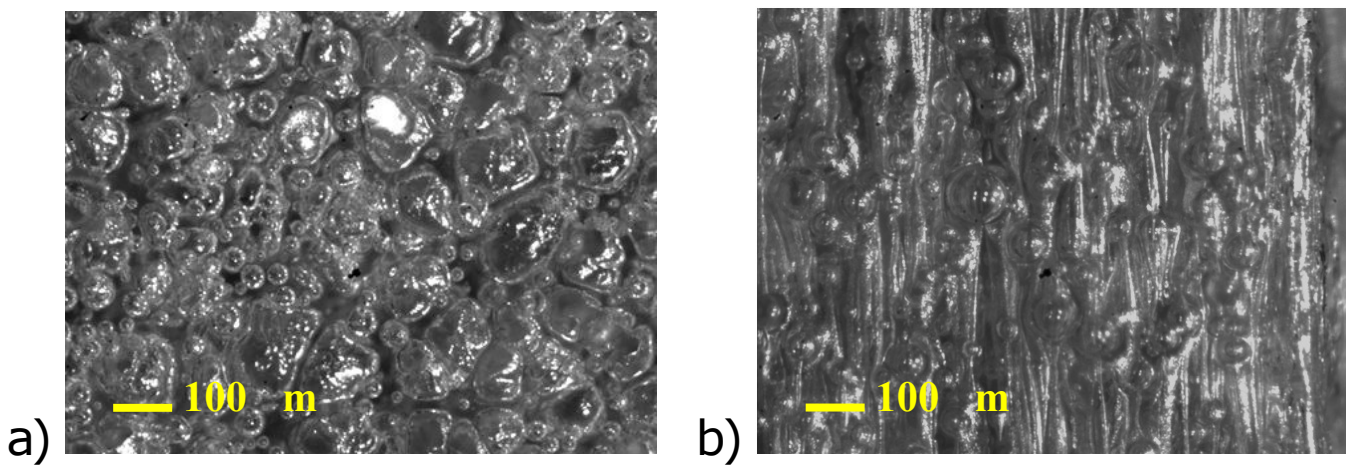

Fig. 7 Optical imaging of the sphere/matrix debonding: a) close to the glass interface of a tack test; b) close to a free surface in the uniaxial tension test.

During the tack test the adhesive is confined between two parallel circular glass plates which are progressively displaced apart to trigger debonding (cf.[16] for details on our custom tack setup). The imaging of the interface region through one of the glass plates (cf. Fig. 7a) reveals that some cavities grow from the site where the spheres were initially apparent, suggesting that the soft adhesive matrix debonds from the spherical inclusions. The cavities grow when increasing the applied displacement, but they remain independent of each others up to the last stages of loading before the tape debonds. This suggests that the matrix itself is not damaged (except at the very end for cohesive failure only) and it progressively becomes a closed soft foam that is able to expand.

In order to confirm this hypothesis we decided to develop a custom loading setup that allows the in-situ SEM investigation (Thermo Fischer Magellan) of the sphere/matrix debonding process during a uniaxial loading test in High Vacuum ($10^{-5}$ mbar). A PI piezoactuator (N-565 linear stage) is used to apply a 26 mm displacement on a sample of initial length of 1 cm in steps of 100 µm every second, which corresponds to an average extensional strain rate of $10^{-2}$ $s^{-1}$. Then periodically the loading is stopped for the one minute time necessary for acquiring SEM and optical images. In order to obtain strains larger than 260%, we had to manually prestretch the sample to a stretch ratio of 2 before clamping it on the 1 cm wide support.

The preliminary optical imaging in Fig. 7b confirms that as soon as the adhesive is submitted to uniaxial strains larger than 15% the hollow spheres start progressively to debond from the matrix. Then for larger strains the microstructure looks like a complex array of stretched fibrils aligned in the direction of the extension.

The SEM images in Fig. 8 provide a better picture of the debonding mechanisms of individual spheres for large applied strains, representative of the the regions a), b) and c) in the loading curve. This confirms that the soft adhesive matrix is progressively debonded from the spheres leading to the formation of elongated cavities which have a much larger volume than the spheres, and which are aligned with the direction of the uniaxial extension. We should remark that our in-situ SEM observations are limited to surface spheres, but the combination with optical images suggests that these mechanisms also happen in the bulk. We can also confirm that the most of the spheres remain intact up to very large applied strains of about 450%, where some of them eventually break in a brittle manner under the action of the lateral contraction of the cavity.

All these combined observations mean that the extensional loading leads to a significant change in the morphology and mechanical properties of the adhesive, which progressively becomes a compressible foam with closed porosity, where large elongated cavities develop around each hollow glass sphere, and eventually the ligaments between cavities become microscopic stretched fibrils aligned in the extension direction as sketched in Fig. 9. We remark that these observations present some analogy with what occurs in filled rubbers[17]. However, the volume changes and the dissipative effects are significantly larger for foam tapes and the sphere/matrix debonding mechanisms occur at a significantly larger scale.

The adhesion between sphere and matrix will be very important to determine the mechanical behavior by triggering the sphere/matrix debonding. In many industrial formulated composites this is optimized by adding some coupling agents. An EDX analysis (cf.[11] for details) did not reveal any surface treatment on the hollow glass spheres. The adhesion of the acrylic matrix on the spheres appears to be quite strong as revealed by the microscale stretched fibrils developed during sphere/matrix debonding as visible in Fig. 8a. This is consistent with the absence of surface treatments on the spheres. Due to the soft viscoelastic nature of the acrylic matrix, the sphere/matrix adhesive contact is very likely to be at least partially reformed again after unloading, which is consistent with the slow recovery observed after unloading in the cyclic extensional measurements. This issue will be discussed further in the ESI.

# 4 Peel force and shape of the debonding region

## 4.1 The instrumented peeling setup

The peeling measurements were performed using the instrumented peel test setup developed in our laboratory and previously described by Villey *et al.*[8]. The adhesive tapes are initially bonded to a flat glass substrate (cf. Section 2.3), which is mounted on a tilted translation stage that moves at the same velocity $V$ as the vertical pulling velocity applied by an Instron 3433 testing machine. This results in a steady-state peeling at a constant angle $\theta$ in the range from $30^\circ$ to $150^\circ$ ($\theta = 90^\circ$ in the present investigation), and a constant peeling velocity $V$ in the range from 3 µm/s to 10 mm/s ($V \in [0.05, 10]$ mm/s in the present investigation). For each test, the measured force reaches a steady-state plateau value $F^{peel}$ after a first crack initiation peak, which is not considered here. Under these conditions the adherence energy can be simply obtained using the simplified Kendall equation[18]:

$$\Gamma = \frac{F^{peel}}{b} \tag{4}$$

where $b$ is the width of the tape.

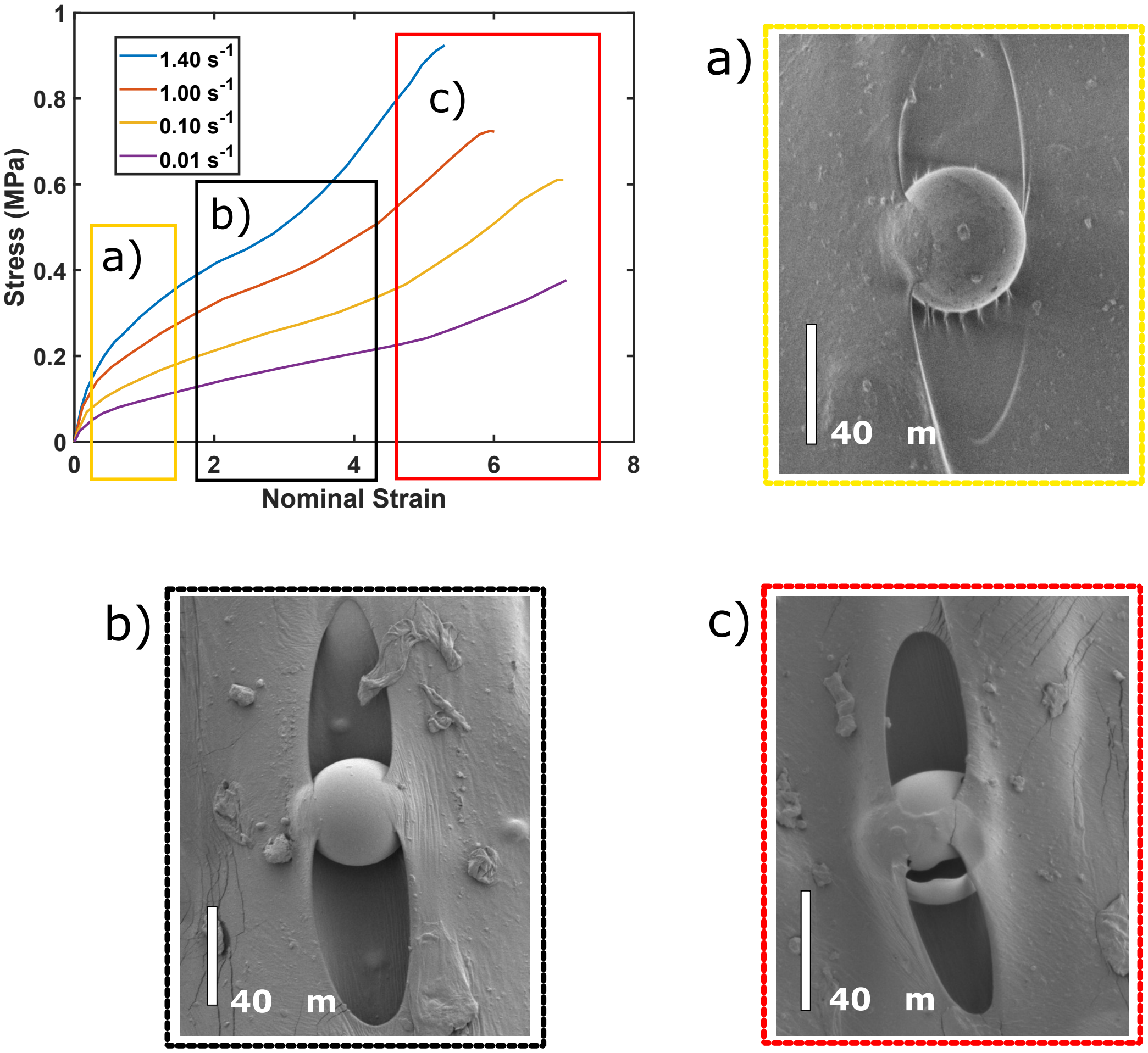

Fig. 8 (Top left) Uniaxial extension curves of the foam tape at variable nominal strain rate. (a), (b) and (c) represent SEM images of different steps of the sphere/matrix debonding corresponding to the same letters on the loading curves.

In order to visualize the peeling mechanisms and estimate relevant strain fields, the side view of the peeling test is imaged by a CCD camera (Baumer VLG-20M, 1624x1228 pixels, 14 fps) coupled with a a series of objectives (VS Technlology, TCH series) with field of view between 2 mm and 14 mm. A typical example can be found in Fig. 10.

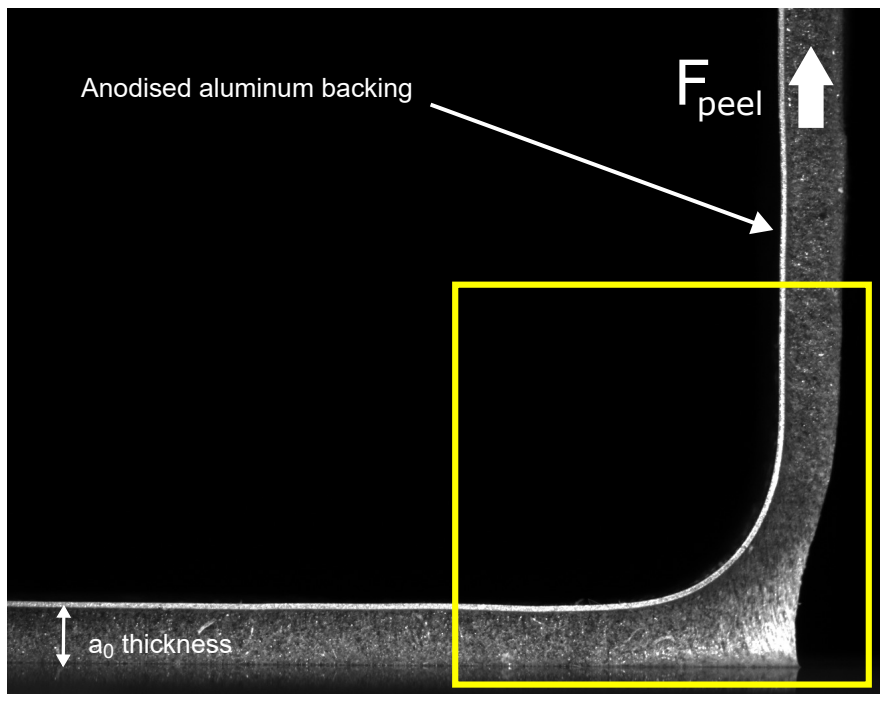

Fig. 10 Side view imaging of the $90^\circ$ peel test of a PSA foam tape with aluminum backing from a glass substrate ($a_0$ = 1.2 mm). The yellow region is then zoomed at the scale of the debonding region in order to investigate its shape changes.

## 4.2 Experimental results for foam tapes

In this section we will present the results of the $90^\circ$ instrumented peeling tests on the GT6012 foam tape as a function of the peeling velocity $V$ and substrate chemistry. Since all the peeling tests resulted in steady-state debonding, the adherence energy can be easily evaluated through Eq. (4) and the results are gathered in

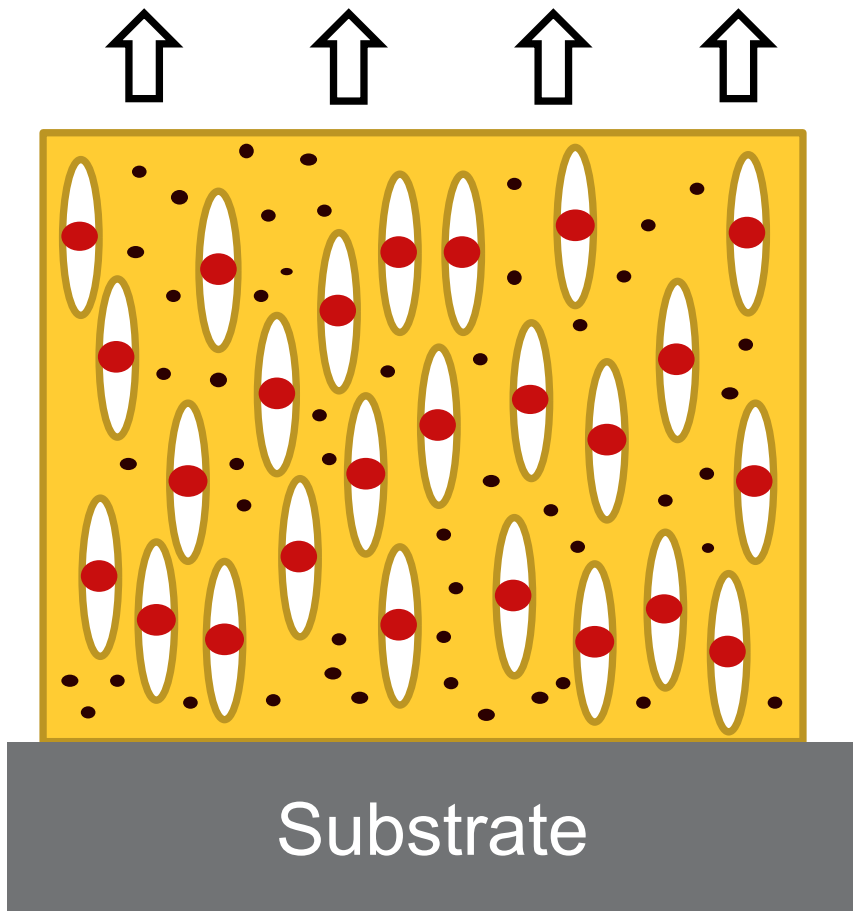

Fig. 9 Sketch of the sphere/matrix debonding mechanism during a vertical extension. Both the cavities and ligaments align in the stretch direction without a macroscopic lateral contraction.

Fig. 11 where either the peeling velocity is changed for untreated glass substrates (red dots) or the substrate chemistry is changed for a constant peeling velocity (blue dots).

Fig. 11 also reports the results of two data series aimed at investigating the effects of repositioning the foam tapes on an untreated glass substrate, which is of interest for car applications. The green curve represents peeling after rebonding a peeled tape on a new substrate, in order to probe the extent of damage of the peeled adhesive. The cyan curve represents the peeling of a new tape applied on a previously debonded substrate, in order to probe the residual contamination of the substrate after debonding. We can remark a partial loss of adherence (-45% for green and -30% for cyan), without changing the overall dependency on the peeling velocity. From a practical point of view, we can note that these tapes preserve a very large adherence of several $kJ/m^2$ after rebonding. These results are discussed in more detail in the ESI.

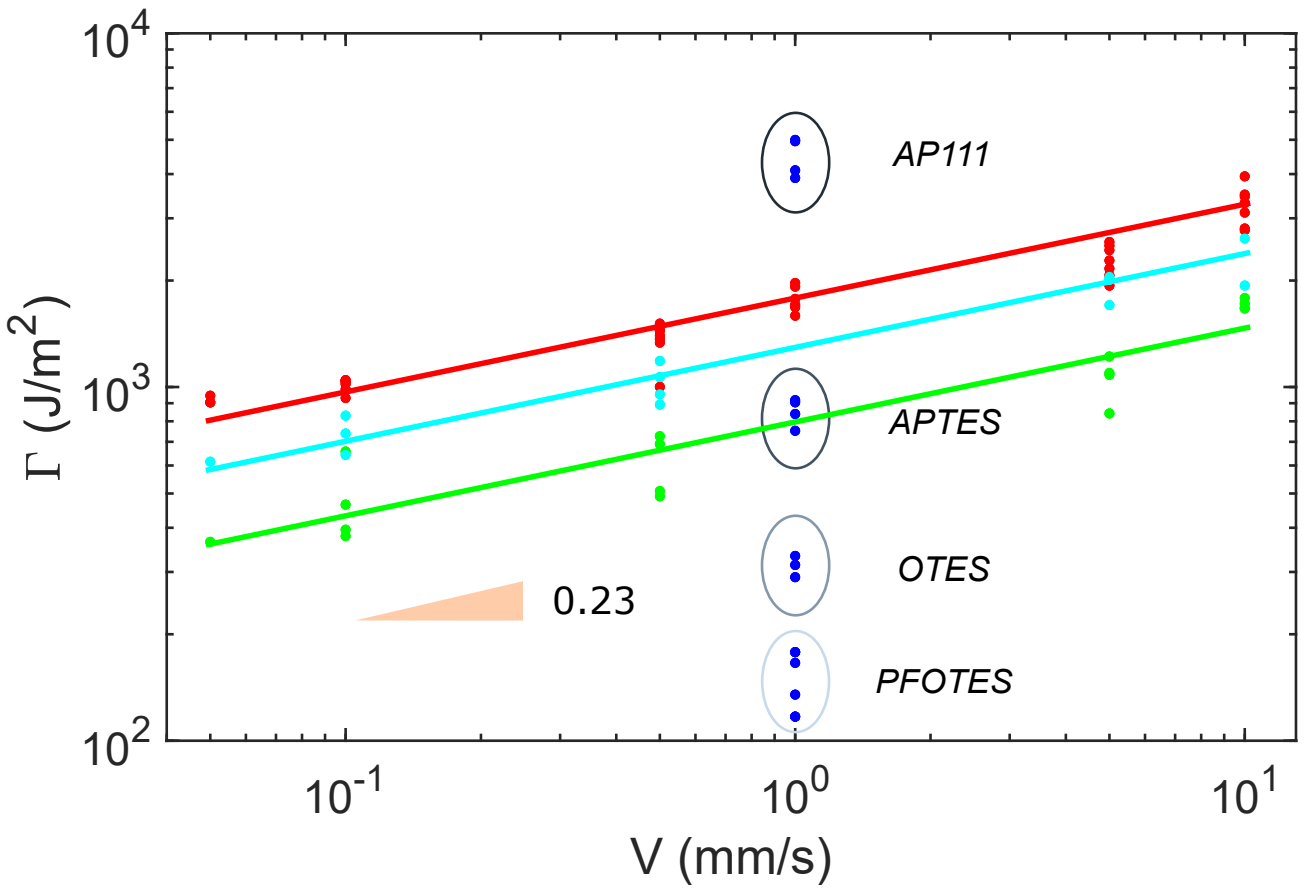

Fig. 11 Log-log plot of the peel energy $\Gamma$ as a function of the peeling velocity V on untreated glass substrate (red/cyan/green) and different surface treatments (blue) as described in section 2.3. The red curve is for the first debonding. The green is for peeling after rebonding a peeled tape on a new substrate. The cyan is for the peeling of a new tape on a previously debonded substrate (the repositioning data are discussed in the ESI).

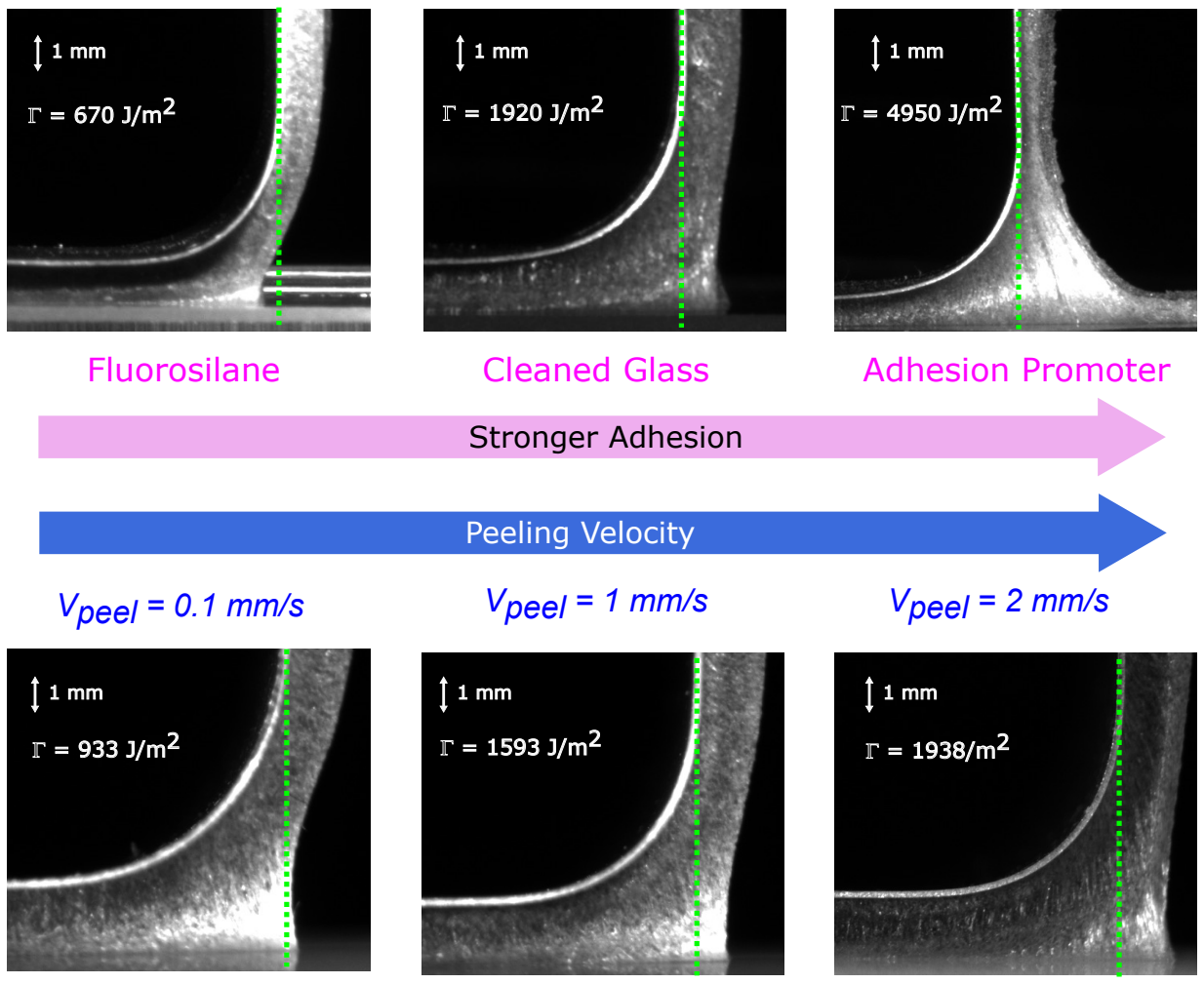

Fig. 12 Shape changes of debonding region when changing adherence by changing peeling velocity (bottom) or increasing surface adhesion by chemical treatments (top). The green vertical line represents the loading line through the backing to be compared with the position of the debonding front.

Some typical side-view snapshots of are presented in Fig. 12 in order to appreciate the large changes in shape that occur as a function of the peeling parameters. We can immediately point out several major differences with respect to the peeling of typical thin office tapes:

A) The first remark is that stick-slip debonding, which is very common in PSAs[19], is never observed in the explored regimes, and it is also not easily obtainable when peeling these foam tapes by hand. The shape of the debonding region is thus very stable during each test and can be averaged over many subsequent images.

B) Both the size and stretch of the debonding region increase

with peeling velocity, which is the opposite trend to what observed in our previous papers on office tapes[7–10].

C) Despite the large strains observed in the debonding region, there is no evidence of the typical morphological instabilities of PSAs such as undulation and fingering of the debonding front, which are typical under weak adherence[20], nor cavitation, fibrillation and fringing at the thickness scale, which are very common under strong adherence[7,21]. The 2D side view is thus very representative of the 3D macroscopic strain field through the whole joint.

D) While in thin office tapes the debonding region changes in size without significantly changing in shape (it essentially remains fibrillar and with a similar aspect ratio[8]), the overall shape of the debonding region in foam tapes undergoes very large changes. For strong adherence, the debonding front runs ahead of the vertical traction line (green dotted line in Fig. 12), and the debonding region looks like an aligned microfibrillar region crossing the whole adhesive thickness. For weak/intermediate adherence, the debonding front trails behind the vertical traction line, and a well defined curved meniscus appears, which is reminiscent of the crack front singularity. For very weak adherence, the size of the debonding region tends to vanish, and the whole thickness of the adhesives seems to undergo a simple macroscopic bending with no appreciable stretching in the direction normal to the backing. Moreover, it is remarkable that increasing the adherence by increasing the peeling velocity or by modifying the surface chemistry leads to similar shape changes in the debonding region as shown in Fig. 12.

Although some finer features of the 2D strain field of the debonding region within the adhesive can be appreciated by visual inspection of the motion of spherical inclusions and of the patterns of aligned microfibrillar regions, the very large gray level changes due to the sphere/matrix microdebonding events make it very difficult to provide a full 2D strain field by Digital Image Correlation techniques. However, the major features can be quantified by focusing on easier observables such as the bending profile of the backing and the crack opening profile of the debonded adhesive, which represent the two boundaries of the strain field experienced by the adhesive layer (cf. Fig. 14a).

Before analyzing the details of the changes of these geometrical features with the peeling parameters, we will evaluate the suitability of the modeling strategy that we developed previously for the adherence energy of office tapes[9], which was based on a fibrillar description of the strain experienced by the adhesive during peeling.

## 5 The equivalent fibril model (EFM)

Following the approach developed by Villey et al.[8], and inspired by Kaelble's work[22], the strain experienced by the adhesive is represented as being equivalent to a visco-hyperelastic foundation, i.e. by an array of individual nonlinear viscoelastic springs that represent the stretching of the adhesive fibrils by the bending of the backing during peeling as sketched in Fig. 13. The shape of the bending profile of the tape backing close to the debonding region during steady-state peeling can be used to infer the strain history experienced by each fibril up to the maximum observed elongation $a_f$ before debonding. The maximum nominal fibril strain can be expressed as:

$$\varepsilon_f = \frac{a_f - a_0}{a_0} \tag{5}$$

where $a_0$ is the initial thickness of the adhesive layer and $a_f$ is the maximum elongation length of the fibrils before debonding or breaking. The average nominal strain rate of the fibrils can be estimated from the peeling velocity $V$ as:

$$\dot{\varepsilon} = \frac{V}{l_s} \varepsilon_f \tag{6}$$

where $l_s$ is the length of the debonding region, as defined in Fig. 13.

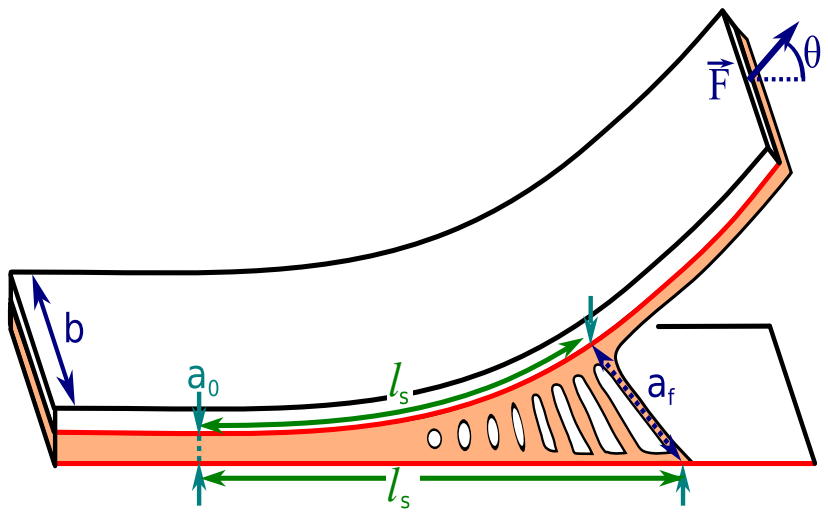

Fig. 13 Sketch of the debonding region during a peeling experiment for a fibrillar cohesive zone according to Villey at al.[8] The adhesive material, of initial thickness $a_0$, is strained and forms fibrils up to a maximum length $a_f$ at the debonding front. The position of the two ends of each fibril are determined by considering that their curvilinear distance $s$ from the left end of the debonding region is the same. We note $l_s$ the length of the debonding region.

Under the hypothesis that the energy required to stretch the fibrils is irreversibly lost at the debonding point by (visco)elastic hysteresis[7], the adherence energy for steady-state peeling can be estimated by the following equation[9], inspired by Gent and Petrich approach[23] and based on the cohesive zone formalism[24]:

$$\Gamma_{EFM}(V) \approx a_0 \int_0^{\varepsilon_f(V)} \sigma(\varepsilon, \dot{\varepsilon}(V)) d\varepsilon \tag{7}$$

where $\sigma(\varepsilon, \dot{\varepsilon})$ is the measured nominal stress/strain curve of the adhesive material that can be measured by extensional rheology tests at different (constant) strain rates[9].

Although this approach has been developed for adhesives that spontaneously form an array of uniaxially stretched fibrils, such as thin office tapes[8], we consider here an extension of this model to describe the adherence energy of foam tapes by assuming that each (initially vertical) strand of the foam tape will act as an equivalent fibril being progressively stretched up to a maximum elongation $a_f$. The protocol for evaluating $a_f$ and $l_s$ from the side images of the debonding region is defined in Fig. 14a. We then use Eqs. (5), (6) and (7) to obtain the average value of the maximum strain $\varepsilon_f$, the average strain rate $\dot{\varepsilon}$ and the adherence energy $\Gamma_{EFM}$ predicted by the Equivalent Fibril Model as a function of the applied peeling velocity, the measured temperature and the specific surface treatment of the glass substrate.

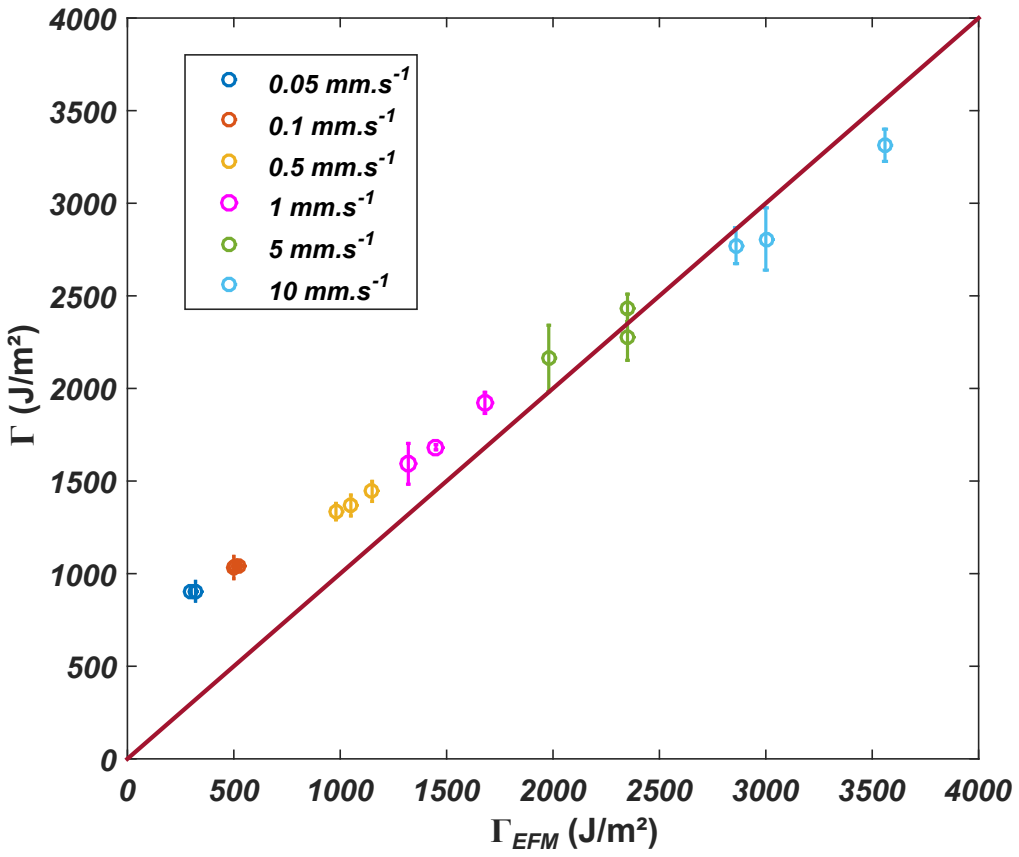

Fig. 15 Comparison between the adherence energy $\Gamma = F^{peel}/b$ measured with the peel tests over two decades of debonding velocities and the prediction $\Gamma_{EFM}$ by the Equivalent Fibril Model for the same value of the strain rate.

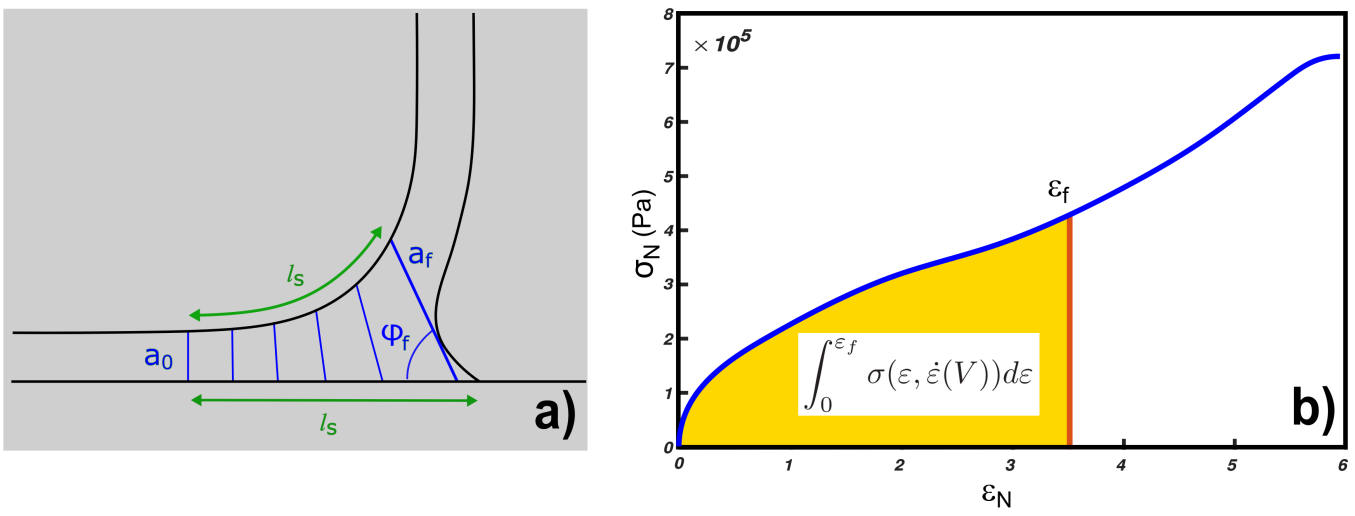

Fig. 14 Implementation of the Equivalent Fibril Model approach. a) Sketch of the geometrical definitions. The most elongated equivalent fibril of length $a_f$ is determined by drawing equivalent fibrils with the same procedure as in Fig. 13 and then selecting the longest one that is contained in the debonding region, which is delimited by the crack opening profile. The tilt angle of the latest fibril is named $\phi_f$. The length of the debonding region $\ell_s$ is approximated by using the crack front position. b) The energy density per unit volume to stretch the equivalent fibrils up to the maximum observed strain is given by the area of the extensional curve for the same nominal strain rate described by Eq. (6).

The results for $\varepsilon_f$ and $l_s$ are plotted in Figs. 17a and 17b. Although we only have a limited number of independent peeling velocities in Fig. 11, we remark that when we plot the evolution of the maximum equivalent fibril strain $\varepsilon_f$ as a function of the measured adherence energy $\Gamma = F^{peel}/b$ the data points show an excellent correlation, which suggests that the observed fluctuations in the measured adherence energy are not simply due to experimental incertitudes, but rather correspond to a real variation of the adherence energy, which can be attributed to the fluctuation of some nominally controlled parameter (either the surface treatment, the bond formation, or the room temperature). In a comparable way to thin office tapes, the experienced strains are very large, but for foam tapes the maximum strain increases with the adherence energy, and thus with peeling velocity, which is the opposite trend with respect to our previous observations on thin office tapes[7–10].

The values of the adherence energy $\Gamma_{EFM}$ predicted by the Equivalent Fibril Model are compared in Fig. 15 with the independent raw measurement of the peeling energy $\Gamma = F^{peel}/b$ obtained from the measured peel force. Once again the correlation is excellent. We can remark that the Equivalent Fibril Model provides a very good estimation of the measured peeling energy in the strong adherence regime $\Gamma > 2000$ $J/m^2$ (which also corresponds to typical working conditions according to the manufacturer's specifications), but it underestimates the peeling energy for weaker adherence. This is not surprising since the side images of the debonding region in Fig. 12 showed strong changes of shape between low and high adherence values. It is only in the large adherence regime that large strains are observed through the whole thickness of the adhesive and with a clear alignment of microscopic fibrillated structures in a similar way to the sketch in Fig. 14a, which is the condition for a sound application of the Equivalent Fibril Model. For lower adherence the large strains are progressively localized in a smaller region close to the debonding front and the equivalent fibril description is not applicable, as will be discussed in more detail in section 6.

We will focus here on the large adherence energy regime, $\Gamma > 2000$ $J/m^2$, in order to interpret the insights that are provided by the Equivalent Fibril Model in the regime where it applies. As shown by Villey at al[8], the equivalent fibril approach allows to interpret the dependency of the adherence energy on experimental parameters (such as the peeling velocity) as the combined and independent effects that these parameters have on the extensional response $\sigma(\varepsilon, \dot{\varepsilon})$ of the adhesive and on the maximum fibril strain $\varepsilon_f(\dot{\varepsilon})$. In particular, when we approximate the cohesive zone behavior of the adhesive layer as a constant average stress $\overline{\sigma}(\dot{\varepsilon})$, up to the maximum fibril extension $a_f(\dot{\varepsilon}) - a_0$, the adherence energy in Eq. (7) takes the simple approximated form:

$$\Gamma(V) = \overline{\sigma}(a_f - a_0) = a_0 \overline{\sigma}(\dot{\varepsilon}) \varepsilon_f(\dot{\varepsilon}) \tag{8}$$

where we can identify the fibril extension $a_f - a_0$ with the product of the initial thickness $a_0$ times the maximum nominal fibril strain $\varepsilon_f$, since in this strong adherence regime the strain is rather homogeneous thought the thickness of the tape.

It is easy to appreciate the independent contributions of the average stress $\overline{\sigma}$ and the maximum fibril strain $\varepsilon_f$. For example, when considering the dependency of the adherence energy on the peeling velocity $V$ in Fig. 11, and representing the velocity dependency as power laws (as it is common for PSA), the exponent for the adherence energy can be split into the sum of two independent exponents:

$$\overline{\sigma} \propto V^{\beta} \qquad \varepsilon_f \propto V^{\gamma} \qquad \Gamma \propto V^{n=\beta+\gamma} \tag{9}$$

Since the average strain rate $\dot{\varepsilon}$ experienced by the fibrils is roughly proportional to the peeling velocity $V$,[8] the exponents $\beta$ and $\gamma$ can be related respectively to the dependency of the average stress $\overline{\sigma}$ and maximum strain $\varepsilon_f$ on the strain rate $\dot{\varepsilon}$ of the equivalent fibrils, which are the main physical ingredients for determining the adherence performances of a tape. On the one hand, the dependency of the average stress on the applied strain rate is systematically positive and it is generally close to the dependency of $E'(\omega)$ as measured by linear rheology[16,25]. On the other hand, the dependency of the maximum strain on the applied strain rate can be either positive or negative depending on the specific PSA, and is presently missing a strong physical modeling.

Although power laws exponents are a weak tool to represent variations over such a limited velocity range, yet they are instructive to compare the relative trends of non-homogeneous variables such as in Eq. (9). For our foam tape, the exponent measured for the rate dependency of the adherence energy $\Gamma(V)$ is $n$ ' 0.23. The exponent for the rate dependency of the maximum strain $\varepsilon_f(V)$ is $\gamma$ ' 0.12 with a positive sign. The very large extension of the cohesive zone does not allow a direct estimation of the average stress $\overline{\sigma}(V)$ by the measurements of the backing profile (such as in Villey et al[8]). However, the use of Eq. (8) allows to estimate the rate dependency of the average stress as $\beta = n - \gamma$ ' 0.11. This can be compared with the strain rate dependency of the extensional measurements $\sigma(\varepsilon, \dot{\varepsilon})$ in Fig. 5, which can be described by a power law exponent ' 0.15. Although the expected relationship $n = \beta + \gamma$ is not strictly satisfied, it is clear that the strain rate dependency of the adherence energy is stronger than the dependency of the stress, which must be attributed to the positive trend of the maximum strain for our foam tape adhesive. We recall that in our previous measurements on office tapes[8], the strain rate dependency of the adherence energy was weaker than the dependency of the stress, which was attributed to the negative trend of the maximum strain.

This result can also explain the tendency of this foam tape not to present stick-slip dynamics. The stick-slip instability is related to a change of slope on the adherence curve $\Gamma(V)$ from positive to negative[26], i.e. to a progressive change of the exponent $n$ from positive to negative after some critical velocity $V_C$. This can only occur when the dependency of the maximum strain on velocity is negative. And in particular when this negative dependency becomes larger than the positive dependency of the average stress on velocity. The steady-state peeling of foam tapes is thus expected to be very stable even beyond the observed velocity range.

Another major remark that can be inferred from the equivalent fibril analysis, is that the observed agreement of the adherence energy predicted by the EFM with the peeling force measurements for foam tapes (in the large adherence regime) is much stronger than for thin office tapes. Notably, in office tapes the measured peel force had the same trend as the predictions based on the fibril model, but it was systematically larger by a prefactor close to five[9], while for foam tapes there is no such mismatch in the large adherence energy regime. The prefactor observed for office tapes was attributed to the fact that the fibrils extension is not indeed uniaxial, since they are rather drawn from an incompressible film, making them stiffer due to higher local confinement, as also supported by numerical modeling[27]. In contrast, in our foam tapes cavitation occurs homogeneously at a smaller scale between the glass spheres and the matrix, effectively changing the incompressible filled adhesive composite into a soft compressible foam. This compressibility transition releases the confinement and the local negative pressure in the adhesive film. The foamed adhesive can then expand without producing macroscopic fibrils at the millimeter scale of the adhesive film thickness. The same kind of cavitation (microscale foaming) was observed during tack tests on confined foams tapes, as well as in the extensional measurements, as shown in Fig. 7. As a result the typical stresses experienced in the equivalent fibrils during the peeling in the strong adherence regime are the same as during the extensional measurements (for the same applied strain rate, and neglecting the effect of triaxiality). This explains why the equivalent fibril model performs much better for foam tapes, with a prefactor decreasing from five to about one. Furthermore, it offers additional support for our earlier assertion that the large prefactor arises from the combined effects of confinement and the incompressibility of office tapes.

## 6 Linking the fibrillar and singularity models

In the previous section we highlighted that in the large adherence regime ($\Gamma > 2000\ J/m^2$) the foam tape adhesive presents a homogeneous large stretch through its whole thickness and the adherence energy can thus be quantitatively modeled by the Equivalent Fibril Model and using the measured large strain extensional behavior of the foam adhesive. This is made possible by the homogeneous small scale debonding of the soft dissipative matrix from the micrometric glass fillers, resulting in the transition from a stiff incompressible composite to a soft compressible closed foam.

However, the Equivalent Fibril Model fails to describe the peeling energy in the case of lower adherence ($\Gamma < 2000\ J/m^2$, cf. Fig. 15). This is not surprising, since the images from the side of the peel front in Fig. 12 show that the foaming transition is not always completed for low adherence, as witnessed by the formation of a localized large strain meniscus at the crack front. We will now focus on a more refined interpretation of the observed shape changes of the debonding region to support the ideas that: 1) for very low adherence most of the adhesive remains essentially a stiff incompressible composite where energy dissipation is limited to and dominated by the local stress singularity caused by the interfacial debonding front; 2) the transition between these two limiting regimes is caused by a progressive spread of the sphere/matrix debonding damage (foaming) through the thickness of the adhesive, and 3) the variations of peeling velocity and substrate chemistry are found to trigger this transition in the same manner, suggesting the existence of a Time-Temperature-Interface Equivalence.

### 6.1 Shape parameters for the debonding region

In the strong adherence regime ($\Gamma > 2000\ J/m^2$) the geometry of the debonding region can be described according to the EFM as the coupling between a flexible peeled backing and an equivalent fibrillar region as sketched in Fig. 13. This simplified description can be characterized by two parameters : the length $l_s$ of the debonding region and the maximum extension $a_f$ of the equivalent fibrils.

However, this simple description is no longer sufficient for smaller values of the adherence where the shape of the debonding region is more complex. We propose here to define a series of additional geometrical parameters as sketched in Fig. 16 in order to quantitatively describe these more complex changes of shape of the debonded region as a function of the adhesive and substrate properties as well as the peeling conditions.

A) *The average radius of curvature of the backing* $R_c$ (repre-

sented in blue on figure 16) is defined by fitting the bending profile of the flexible backing by a single circle that best fits its overall shape. The $x$ coordinate of the center of this circle is also used to define the starting point of the debonding region, which extends up to the debonding front over a length $l_s$.

B) *The interfacial debonding angle* $\alpha$ (represented in red in Fig. 16) is defined by drawing the tangent to the strained adhesive meniscus close to the interfacial debonding front (over a conventional distance $a_0/10$)[28]. This parameter is a good candidate to represent the competition between the local stress concentration and the progress of the foaming transition.

C) *The suction length* $e$ (represented in yellow on figure 16) is defined by first drawing a line that starts from the debonding front and reaches the adhesive debonding profile in the point where it deviates from the undeformed bending profile (black dashed circle). Then evaluating the maximum distance $e$ from the debonding profile. This new length-scale provides an indicator of the amount of shear induced by the stretching of the adhesive in the debonding region, i.e. the tendency to preserve volume conservation in the adhesive, or the degree of compressibility.

In order to better appreciate the significance of $\alpha$ and $e$, we performed a numerical simulation of the shape of the debonding region in the peeling of a soft hyperelastic material that is either incompressible or easily compressible. The results are presented in the ESI. For an incompressible material $\alpha$ is small and $e$ is large. For a compressible material $\alpha$ is close to the equivalent fibril angle $\phi_f$ (cf. Fig. 14a) and $e$ is vanishing.

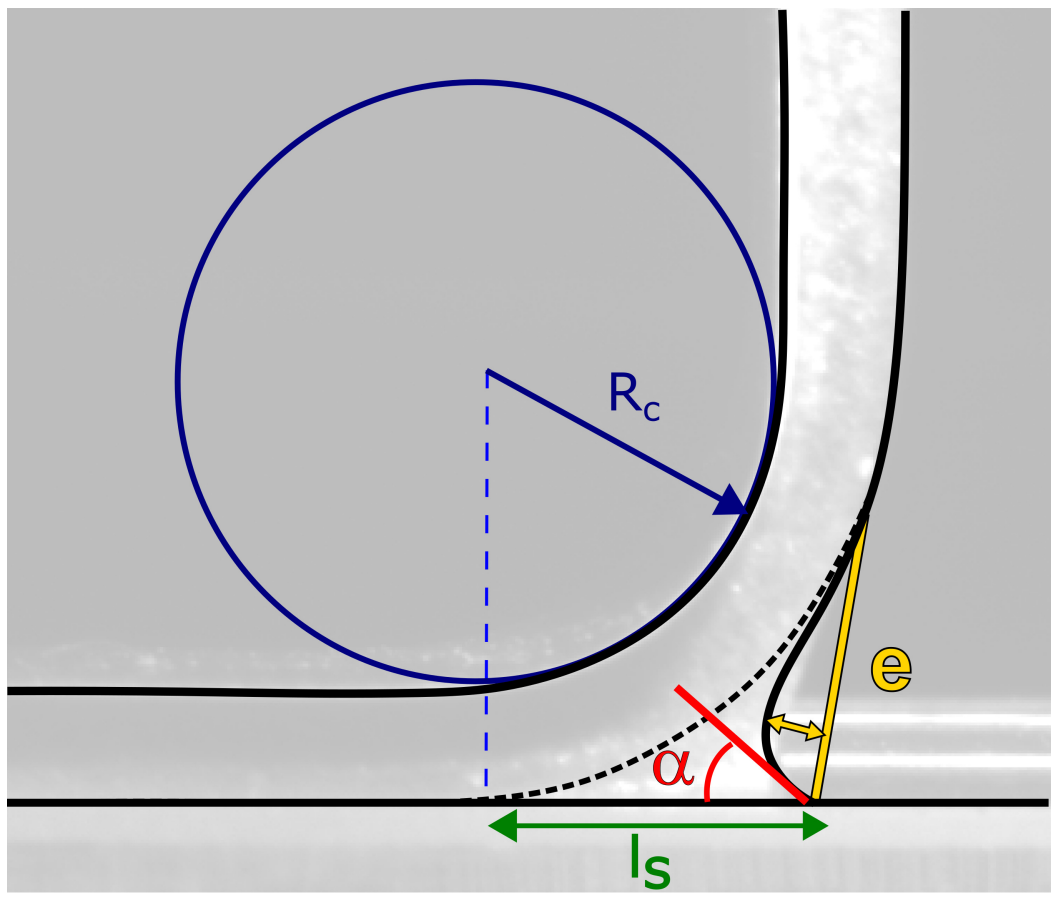

Fig. 16 Sketch for the definition of the enriched geometrical parameters for the shape of the debonding region. $R_c$ is the average curvature radius of the backing. $\alpha$ is the interfacial debonding angle (fitted at a scale $a_0/10$). $e$ is the suction length as defined in the main text.

## 6.2 Master curve for the adherence energy

The evolution of these geometrical indicators is reported in Fig. 17 for the two series of experiments where the adherence was modified by either changing the peel velocity for a fixed substrate chemistry (red data) or by changing the chemical treatment of the surface (i.e. the level of interfacial adhesion) for a fixed peeling velocity (blue data). In order to compare the two data series on a same graph, we decided to use the measured adherence energy as the independent variable. This emphasizes one of the major results of our work: namely that all these geometric indicators seem to fall on a single master curve. This conclusion is further reinforced by Figs. 18 and 19, where two more data series obtained by repositioning the foam tapes (cf. Fig. 11 and ESI) have been added and are found to follow the same trends. In other words: no matter which parameter was changed in order to attain a given level of adherence (measured peel force), we observe the same geometrical change of shape of the debonding region.

This result has the very useful practical consequence that a single image from the side of the debonding region during steady-state peeling can be used to assess the adherence energy without the need to measure the peel force (after a first calibration of the adhesive tape). On a more fundamental perspective, this original and surprising result, which could be named Time-Temperature-Interface Equivalence, provides interesting keys to understand the mechanisms behind the exceptional performance of foam tapes.

We will now proceed with a more detailed analysis of the evolution of the geometrical indicators with the adherence energy, with the objective of providing some mechanical interpretations that support the scenario of a progressive transition from singularity-based models to fibrillar models due to the progressive spreading of the foamed (damaged) region from the crack front region to the whole thickness of the adhesive.

In Fig. 17 we observe that both the interfacial contact angle and the suction length present three different regimes. A low adherence regime for $\Gamma < 1000\ J/m^2$. A large adherence regime for $\Gamma > 2000\ J/m^2$ (that was discussed in Section 5) and an intermediate transition region. These will be described in the following sections along with their mechanical interpretation.

## 6.3 Low adherence regime

In the low adherence regime $\Gamma < 1000\ J/m^2$ the shape of the debonding region is very different from the EFM scenario and the large strains are limited to a small region close to the crack front.

In the very low adherence limit $\Gamma \ll 1000\ J/m^2$, which is illustrated by Fig. 18a, the large strain region of size $l_s$ is almost vanishing. Most of the adhesive thickness is thus undamaged (no sphere/matrix debonding) and behaves as a stiff (MPa) incompressible composite. Since most of the curved portion of the backing is out of the cohesive zone, the debonded tape can be described as a free elastic bi-layer in bending according to the Euler elastica model[29]. Its average radius of curvature $R_c$ is thus expected to scale as the Euler radius $R_E$:

$$R_c \sim R_E = \sqrt{\frac{E_b I_b}{F^{peel}}} \tag{10}$$

where the subscript $b$ refers to the backing of the tape, and the contribution of the adhesive layer to the bending stiffness can be neglected. Moreover, since $F^{peel} = \Gamma/b$ and $I_b \sim b h_b^3$, we can relate the bending radius in peeling to the elasto-flexo-adhesive length[29]:

$$R_c \sim \ell_{EFA} = \sqrt{\frac{E_b h_b^3}{\Gamma}} \tag{11}$$

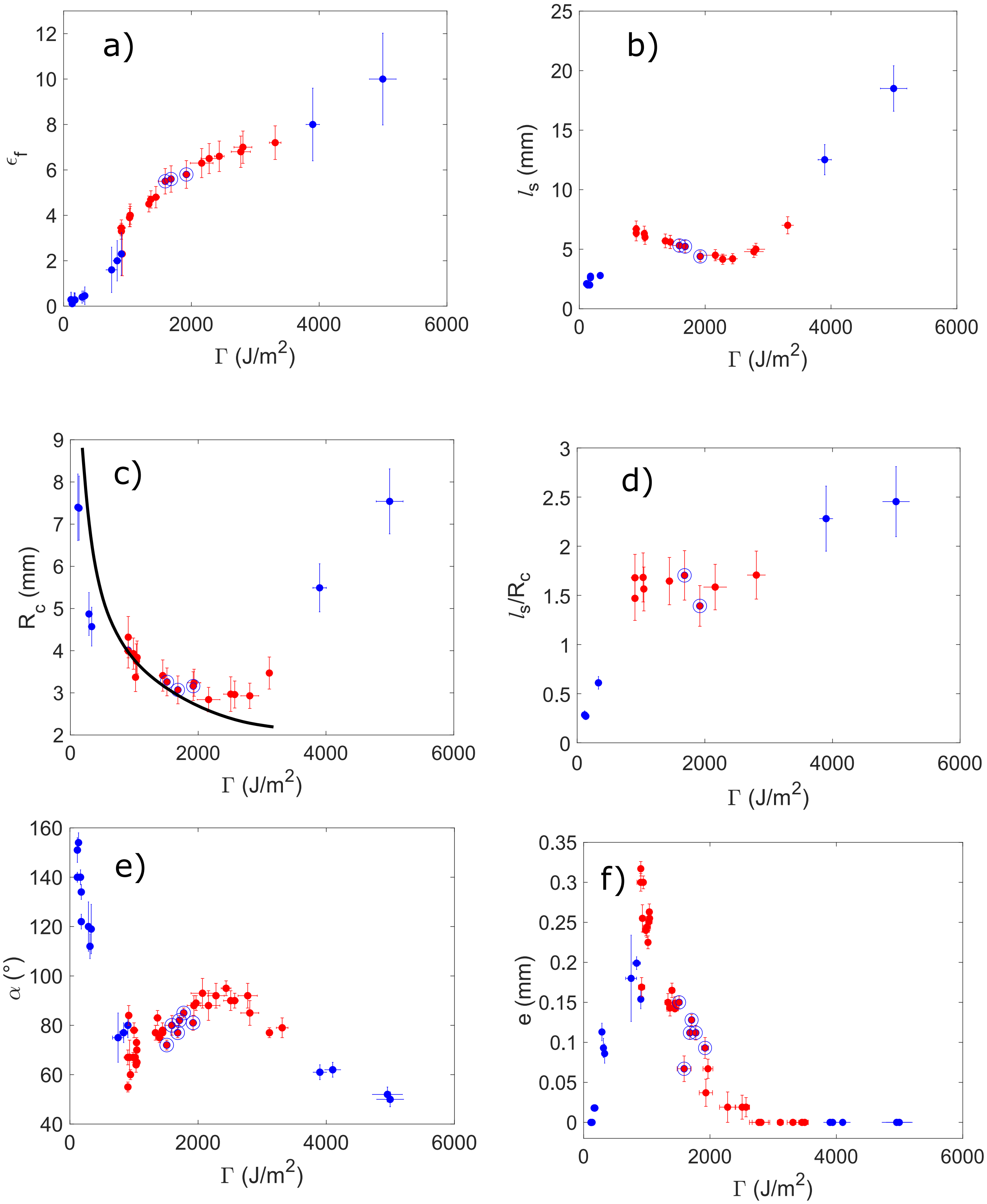

Fig. 17 Evolution of the geometrical shape parameters as a function of the adherence energy. a) maximum fibril strain $\varepsilon_f$, b) length of the debonding region $l_s$, c) radius of curvature of the backing $R_C$, d) rapport $l_s/R_C$, e) interfacial debonding angle $\alpha$, f) suction length e.

This equation describes well the initial decreasing trend of the bending radius $R_c$ with adherence energy as plotted in Fig. 17c.

When focusing on smaller length-scales $r \ll a_0$ (where $r$ is the distance from the interfacial crack front) the strain fields should rather be described by the stress/strain singularity around the crack front. The large strain region at the crack tip can be considered as a very small process zone where the adhesive has undergone damage by sphere/matrix debonding (foaming). Since its size $l_s$ becomes smaller than the reference mesoscale $a_0/10$, where the interfacial debonding angle $\alpha$ is measured, the latter will become very large and close to $180^\circ$ (cf. Fig. 17e). Following the same reasoning, the suction length $e$ is vanishing because the size of the large strain meniscus is vanishing in the limit of low adherence (cf. Fig. 17f). The maximum nominal fibril strain $\varepsilon_f$ is vanishing as well (cf. Fig. 17a), since according to Eq. (5) it is evaluated by averaging over the whole adhesive thickness $a_0$, which is essentially unstrained.

When $\Gamma$ increases, still remaining less than 1000 $J/m^2$, the size of the large strain region $l_s$ becomes appreciable at the mesoscale $a_0/10$ and yet it is smaller than the adhesive thickness $a_0$ as illustrated by Fig. 18b. The development of a significant suction length $e$ in the large strain region reveals that most of the adhesive, even if partly damaged, still behaves as almost incompressible. The traction applied at the crack front results in a strong negative pressure, which induces an inward shearing of a local meniscus of increasing size. This explains the decrease of the measured interfacial debonding angle $\alpha$ down to about $70^\circ$ (cf. Fig. 17e). The maximum nominal fibril strain $\varepsilon_f$ increases significantly up to 200% (cf. Fig. 17a), but it it still results from the averaging of a very inhomogeneous field.

## 6.4 Intermediate transition regime

In the intermediate adherence regime, between 1000 $J/m^2$ and 2000 $J/m^2$, the trend of both the interfacial debonding angle $\alpha$ and the suction length $e$ are inverted (cf. Figs. 18 and 19). After reaching a maximum at 1000 $J/m^2$ (corresponding to Fig. 18c) the suction length $e$ starts decreasing until vanishing completely at 2000 $J/m^2$ (corresponding to Fig. 18d). This can be interpreted as a consequence of the progressive spread of the damaged foam region though the thickness $a_0$ of the adhesive. The associated progressive release of the incompressibility, leads to the drop of the negative pressure in the growing large strain region, and thus to the disappearance of the shear meniscus (cf. simulation in the ESI).

The debonding profile becomes more straight and the local fibril alignement becomes more representative of the main tension line, which develops through the thickness of the adhesive. The interfacial debonding angle $\alpha$ becomes a simple description of the tilted angle $\phi_f$ of the latest stretched equivalent fibrils (cf. Fig. 14a). The strain field becomes more homogeneous and large trough the whole thickness $a_0$. The average strain $\varepsilon_f$ (5) increases significantly up to 600% and it becomes a better representation of the homogeneous strain through the equivalent fibrils. When the extension of the large strain region $l_s$ reaches a comparable size to the average bending radius $R_C$, the crack front is just below the vertical line of application of the peeling force (cf. green line in Fig. 12). The interfacial debonding angle $\alpha$ aligns with the peeling angle $\theta$ and thus reaches its maximum value of $90^\circ$.

## 6.5 Large adherence regime

In the large adherence regime $\Gamma > 2000\ J/m^2$ the foaming is complete through the whole thickness $a_0$ of the adhesive, as witnessed by the vanishing of the suction length $e$. The compressible foamed adhesive can thus undergo very large strains through the whole thickness without the need for significant lateral contractions. The strain field in the adhesive can now be described by the Equivalent Fibril Model as in Section 5. The adhesive strands are stretched with a homogeneous strain and bear a homogeneous uniaxial stress $\overline{\sigma}$ aligned with the equivalent fibril direction. Under these conditions the interfacial debonding angle $\alpha$ is a simple description of the tilted angle $\phi_f$ of the latest and most extended equivalent fibril (cf. Fig. 14a), which has a length $a_f - a_0$.

Since the fibrils are pinned to both the inextensible backing and the substrate (as sketched in Fig. 13), the interfacial debonding angle $\alpha = \phi_f$ can be geometrically estimated based on the length $a_f - a_0$ of the last fibril and the radius of curvature $R_C$ of the backing. When $\ell_s$ becomes larger than $R_C$, the crack front moves ahead of the vertical peeling line (c.f. green line in Fig. 12), and the latest fibrils are tilted leading to a progressive decrease of the interfacial debonding angle $\alpha$ below $90^\circ$ as shown in Fig. 17a. When this approaches $45^\circ$, any further increase of $a_f - a_0$ leads to an identical increase of $R_C$, and $\alpha$ is thus saturated to a value close to $45^\circ$.

The increase of the adherence in the large adherence energy is driven by the increase of the maximum extension $a_f - a_0$ of the equivalent fibrils. According to Eq. (10) the Euler radius $R_E$ is a decreasing function of the peeling force. When the fibril extension $a_f - a_0$ becomes larger than the Euler radius $R_E$, then the length of the cohesive zone $l_s$ becomes larger than the Euler radius too. The bending profile can not be treated any longer as a free elastica, but it is modified by the action of the cohesive stress $\overline{\sigma}$, which tends to reduce the curvature and thus increase the bending radius $R_C$, as observed in Fig. 17c.

In our foam tape, the cohesive stress $\overline{\sigma}$ is very large ($\overline{\sigma} \sim 400$ MPa) and it is found to dominate over the bending stiffness of the thin aluminum backing. When neglecting the bending stiffness of the backing, the curvature radius $R_C$ can be modeled as a tight rope that is curved into a quarter of a circle of radius $R_C$ under the competing action of a tangent tension $F^{peel}$ and a distributed normal cohesive stress $\overline{\sigma}$:

$$R_c = \frac{\Gamma}{\overline{\sigma}} = \frac{F^{peel}}{b\overline{\sigma}} \tag{12}$$

We remark that this equation is formally analog to the Laplace equation relating the surface tension $\gamma$ in a curved liquid interface to the pressure difference $\Delta p$ across the curved surface[30]:

$$R_c = \frac{\gamma}{\Delta p} \tag{13}$$

According to Eq. (12), the fact that the radius of curvature $R_C$ increases with the adherence energy $\Gamma$ is thus the indication that the peeling force $F^{peel}$ increases faster than the cohesive stress $\overline{\sigma}$, as discussed in Section 5. Since in the large adherence regime we can write $\Gamma = \overline{\sigma}(a_f - a_0)$, we expect the bending radius $R_C$ to increase in a proportional way to the maximum fibril extension $a_f - a_0$:

$$R_c = \frac{\Gamma}{\overline{\sigma}} \simeq a_f - a_0 \tag{14}$$

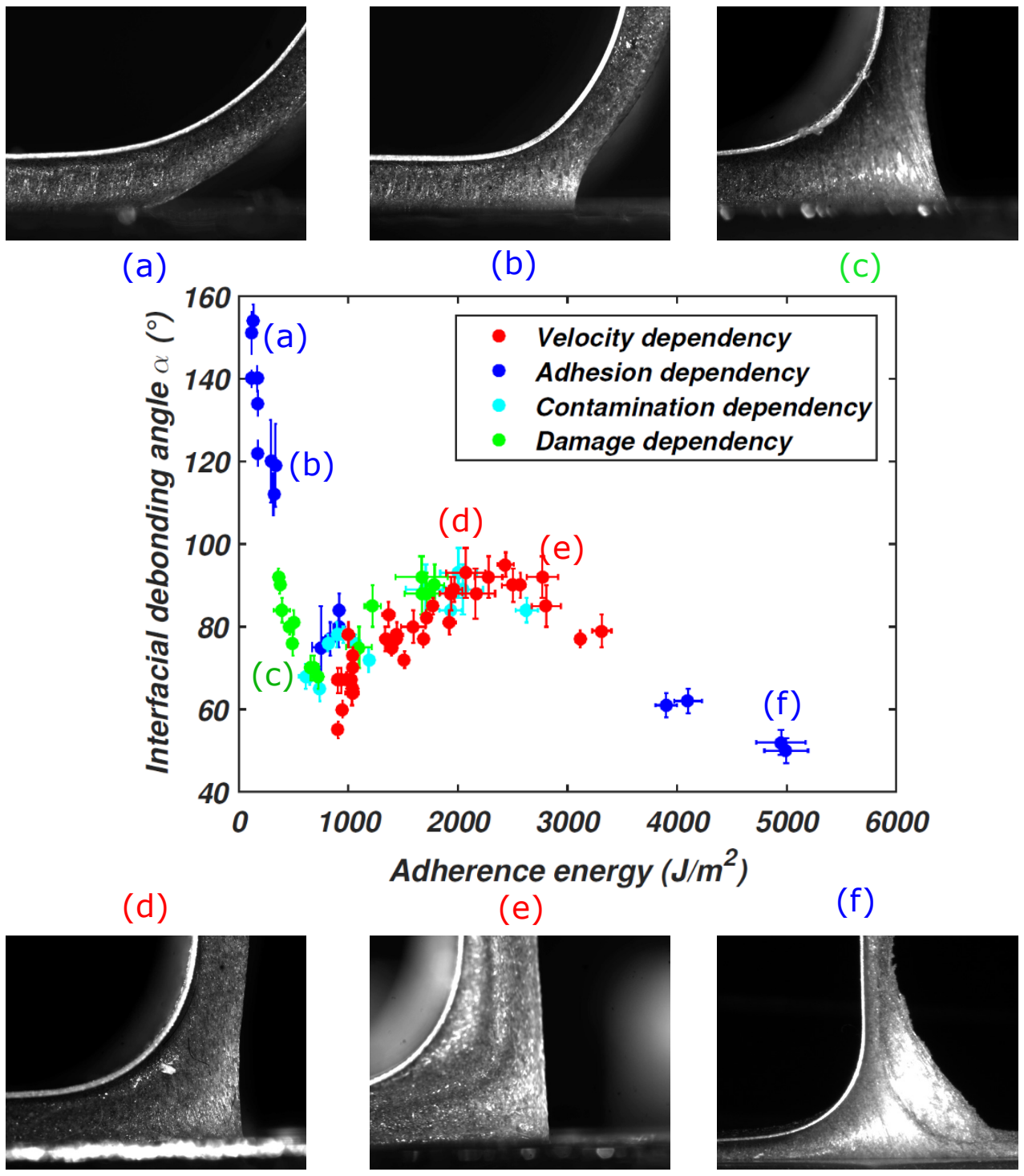

Fig. 18 Interfacial debonding angle $\alpha$ measured in triggering adherence energy thanks to the peeling velocity (in red), substrate surface chemistry (in blue), the substrate surface contamination (in cyan) and using damaged adhesive (in green). For six points, an image of the debonding region during the peeling is displayed.

The data in Fig. 17 confirm that in the large adherence regime ($\Gamma > 2000\ J/m^2$), the three geometrical quantities $l_s$, $R_c$ and $a_f - a_0$ become of the same magnitude and grow together when the adherence is increased. The geometry of the debonding region tends to grow with a constant aspect ratio, and a constant debonding angle $\alpha \sim 45^\circ$ (cf. Fig. 17a).

The transition between the Euler and Laplace regimes for the curvature radius $R_C$ can be determined by the crossing point where the Euler radius becomes smaller than the Laplace radius:

$$R_E = \sqrt{\frac{E_b h_b^3}{\Gamma}} < R_L = \frac{\Gamma}{\overline{\sigma}} \tag{15}$$

resulting in the condition:

$$\Gamma < h_b \left(E_b \overline{\sigma}^2\right)^{1/3} \simeq 2800 J/m^2 \tag{16}$$

which is close to location of the observed change of slope of the measured radius of curvature $R_C$ in Fig. 17c.

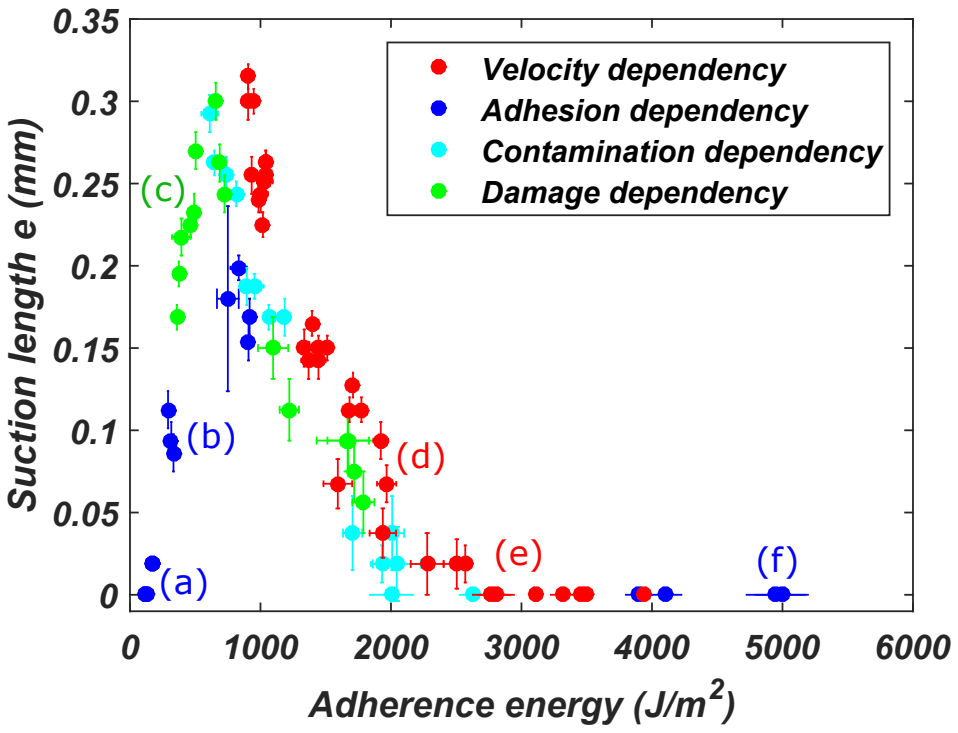

Fig. 19 Suction length e measured in triggering adherence energy thanks to the peeling velocity (in red), substrate surface chemistry (in blue), the substrate surface contamination (in cyan) and using damaged adhesive (in green).

## 7 Conclusion

The exceptional adhesive performance of foam tapes has been investigated by combining microstructural characterization, identification of the microscopic dissipative mechanisms and of their role on the large strain behavior, imaging of their spatial organization during peeling, and combining all these information to model the peel energy. The following big picture emerges.

By filling a soft acrylic adhesive with a high volume fraction of hollow glass spheres into a thick millimetric layer of composite adhesive, foam tapes can overcome the conflict between the peel, tack and shear performances while remaining light and thus provide a good candidate for both structural applications and shock resistance. In its pristine condition foam tapes behave like a stiff (MPa) incompressible composite with an elastic character at long time scales, which ensures good performances in long lasting static loads such as the shear test. When undergoing faster and intense loads, the matrix debonds from the spheres and becomes a soft dissipative compressible foam, which allows to dissipate large amounts of energy and thus provide exceptional performances also in the peel or tack tests.

While linear viscolasticity tests such as DMA only probe the mechanical properties of the stiff incompressible composite, the sphere/matrix debonding is revealed by the nonlinear extensional tests. Since the typical ten to hundred micron scales of the composite structure are small in front of the millimeter thickness of the adhesive, the sphere/matrix debonding can be homogenized into a macroscopic damage law. This completes the visco-hyperelastic behavior providing enhanced energy dissipation that is revealed by a strong hysteresis in the cyclic loading. Up to significant large strains neither the matrix nor the spheres are damaged, and the macroscopic damage, that we refer to as ‘foaming’, corresponds to their progressive debonding, which softens the adhesive and makes it compressible and stretchable. Moreover, the sphere/matrix adhesion can recover after unloading, with the help of time and temperature (cf. ESI). These features provide foam tapes with damage tolerance and self healing properties.

When peeling foam tapes with a stiff flexible backing and a progressively increasing force, the foaming is initially confined to a very small region close to the crack front singularity (weak adherence limit) and most of the remaining adhesive is essentially unstrained during the peeling. When increasing the peel force in an intermediate adherence regime, the foaming progressively spreads to a larger fraction of the adhesive thickness, thus increasing the amount of energy dissipation. In the large adherence regime the foaming is completed through the whole thickness of the adhesive and the strain field is better described as equivalent to a visco-hyperelastic foundation. Any further increase in the peeling force leads to the increase of the maximum strain experienced by the adhesive and the increase of the adherence energy is well captured by the Equivalent Fibril Model. We can thus extend the adherence modeling based on the description of the adhesive as a cohesive zone developed for thin office tapes by Chopin et al[9] to the large adherence regime of foam tapes. We remark that this model works quantitatively even better for foam tapes than for thin office tapes, since the foaming transition efficiently releases the confinement of the adhesive on a small homogenized scale, thus suppressing the morphogenetic instabilities induced by incompressiblity at the scale of the adhesive thickness such as cavitation, fringing and fibrillation. The analysis of the variation of the geometrical descriptors of the shape of the debonding region supports the picture of a progressive transition from the singularity models to the fibrillar models due to the spreading of the foamed (damaged) region from the crack front region up to affecting the whole thickness of the adhesive.

The fact that the shape changes undergone by the debonding regions are found to be the same for different experimental conditions that result in the same adherence energy (such as peeling velocity changes, modification in the substrate chemistry, or repositioning the tape after debonding) reveals an intriguing Time–Temperature–Interface Equivalence. This provided interesting keys to understand the mechanisms behind the exceptional performance of foam tapes. Moreover, it suggests that simple imaging of the debonding region during the peeling can be used to asses the adherence energy without the use of a force measurement, which can be very useful for performing easier and cheap quality tests.

This work has shed light on several fundamental mechanisms which are at the origin of the exceptional adherence performance of a specific foam tape typically used for automotive applications. However, the arguments on the dissipation mechanisms are quite general and open a wide path for future developments in the design of foam tapes for different specific applications by investigating the effects of adjusting the geometry of the sphere distribution, the rheology of the matrix and the adhesion between spheres and matrix.

On a more fundamental point of view, this work reports for the first time a visualization, on the same system, of the transition between the two modeling strategies based respectively on the stress singularity and the viscoelastic foundation, which provide a significant step forward in the modeling of the adherence and toughness of soft and dissipative materials.

## Conflicts of interest

There are no conflicts to declare.

## Data availability

The data supporting the findings of this study are included in the main text and supplementary information provided with this manuscript. Additional datasets generated or analyzed during the study are available from the corresponding authors upon reasonable request.

## Acknowledgements

We thank L. Olanier for his help in the design of the experiments. We thank Renault for funding this work together with ANRT, for sharing their X-tomography facility and as well as for insightful discussions with some of their members such as P. D'Herlincourt, M. Allochet, N. Oudin-Barrois and L. Passemard. We also thank the 3M members F. Gervais and C. Barrios for insightful discussions about foam tapes.

## Notes and references